\documentclass[letterpaper]{article}

\usepackage[T1]{fontenc}

\usepackage{geometry}
\usepackage{setspace}

\usepackage[articletitle=true]{achemso}

\usepackage{graphicx}
\usepackage{float}
\newfloat{scheme}{htbp}{los}
\floatname{scheme}{Scheme}
\floatname{chart}{Chart}
\newfloat{graph}{htbp}{loh}

\usepackage{chemformula} 
\usepackage[version = 4]{mhchem} 

\usepackage{authblk}
\author[1]{Alberto Grau}
\author[1]{Laura Mercadé}
\author[1]{Amadeu Griol}
\author[1,*]{Alejandro Martínez}
\affil[1]{Nanophotonics Technology Center, Universitat Politècnica de València, Valencia 46022, Spain. }

\title{Injection Locking and Synchronization of Silicon Optomechanical Crystal Microwave Oscillators}
\date{*Email: amartinez@ntc.upv.es}

\begin{document}

\maketitle

\begin{abstract}
  Optomechanical cavities driven into the phonon-lasing regime can serve as photonic microwave oscillators and generate optomechanical frequency combs whose line spacing is set by the mechanical frequency. A previous free-running realization using a silicon optomechanical crystal cavity with a mechanical frequency around 4 GHz resulted in highly stable generation of a set of comb lines, with a remarkably low phase noise for the fundamental harmonic. In this work, we study the same optomechanical cavity in a closed-loop configuration. By externally modulating the driving laser with the photodetected tone and using a fiber-loop cavity, we observe improved phase noise compared to the free-running optomechanical cavity. In a second experiment, we show that the self-sustained mechanical motion can be synchronized to an external tone that modulates the driving laser when the detuning between the free-running mechanical oscillation and the injected tone lies within the Arnold tongue. Under synchronization, we observe a large improvement in the long-term stability of the higher-order harmonics. Our results suggest that silicon optomechanical cavities can be key building blocks in photonic integrated circuitry for on-chip processing of microwave signals with applications in terrestrial and satellite wireless networks and ultra-sensitive mass sensors. 
\end{abstract}

\section*{Keywords}

Cavity optomechanics, photonic microwave oscillator, synchronization, injection locking, phonon lasing.

\section{Introduction}

Cavity optomechanics investigates the interaction between optical and mechanical modes confined within a cavity and the rich phenomena arising from their coupling \cite{AKM14_RMP,PEN14-NP}. For example, driving an optomechanical cavity in the blue-detuned regime above a certain threshold power can lead to mechanical self-sustained oscillations (also called phonon lasing) where a narrow and stable tone at the mechanical resonance frequency modulates the input laser \cite{KIP2005-PRL, HOS2006-PRA, NAV2015-SR, MER21_PRL}. Stronger cavity driving eventually leads to a cascaded process in which multiple, evenly spaced lines modulate the input \cite{KIP2005-PRL, MER20_NP}, mimicking an optical frequency comb of an optomechanical nature \cite{MIR18_NJP}. \textcolor{black}{When implemented in optomechanical crystals (OMCs), these oscillations can reach frequencies of several gigahertz, since the periodic patterning simultaneously confines optical and mechanical modes within the same wavelength-scale volume\cite{EIC09-NAT}, yielding high-frequency mechanical modes with large optomechanical coupling rates ($g_{\mathrm{OM}}$) \cite{MER20_NP}.} Phonon lasing therefore provides a promising mechanism for realizing highly compact, on-chip photonic microwave oscillators (PMOs)\cite{Yao96-JOSAB}, of practical relevance in wireless networks, radar systems, microwave photonics, and precision sensing. 

Previous experiments have evaluated the stability performance - in terms of either the phase noise or the Allan deviation - of optomechanical cavities as free-running PMOs \cite{LUA14_SR, TAL11_OE, IDJ20_NPho, Gho19-APLPhot, MER20_NP}. Despite the presence of several sources of noise, such as thermal and intrinsic noise, frequency jitter, and frequency drift \cite{FON14_PRA, SAN16_NN}, phase noise values below -100 dBc/Hz at 100 kHz for frequencies around 4 GHz have been reported in a silicon optomechanical crystal cavity \cite{MER20_NP}. Although this stability has been enough to perform mixing experiments with realistic wireless signals \cite{MER21_LPR, MER22_JLT, FIT24_JLT, FIT25_IPJ}, there is still room for improvement to achieve a performance similar to that of Kerr microcombs in ring resonators \cite{Kudelin2024, Sun2024, Zhao2024}. \textcolor{black}{One possible stabilization approach consists of detecting the generated microwave tone and electrically reinjecting it into the same cavity after introducing a controlled delay \cite{HOR23-ACSPhot,Parsa2024}. Such delayed closed-loop operation, widely used in optoelectronic oscillators \cite{Maleki2011}, can be characterized by an equivalent delay-line quality factor $Q_{\mathrm{d}} = 2\pi f_{\mathrm{M}}\tau_{\mathrm{g}}$, where $f_{\mathrm{M}}$ is the oscillation frequency (the phonon lasing frequency for an optomechanical oscillator) and $\tau_{\mathrm{g}}$ is the loop group delay. Within the effective feedback bandwidth, this suppresses frequency fluctuations and reduces the phase-noise spectral density, with the achievable reduction determined by the loop delay, feedback strength, and noise introduced by the feedback path. Reductions of the order of several tens of dB have been demonstrated experimentally in optomechanical oscillators operated in the phonon lasing regime, particularly at intermediate and high offset frequencies \cite{HOR23-ACSPhot,CHE24_ACSP}.}

Another method that has been proven successful in increasing stability is injection locking to an external radiofrequency (RF) source \cite{HOS08_APL, KNU10_PRL, HUA18_OE, ROD21_NCom, ARR21_NP,NAV22_CP,ALO24-APLPhot}. Unlike self-injection locking, in which the photodetected signal is fed back to modulate the driving laser, external injection locking uses a highly stable external RF tone to modulate the optical drive. This approach is not limited to optomechanical systems and has been applied to several other classes of oscillators \cite{LEE07_PTL, ZHA13_IPR, FU17_OC, WAN21_OE}. For the case of an optomechanical cavity, if the frequency of the modulating tone lies in the Arnold tongue of the mechanical oscillator \cite{ARR21_NP}, it becomes synchronized (locked) to the external reference signal, largely increasing its stability. Despite all these previous notable experiments, synchronization of a GHz breathing-like mechanical mode of an optomechanical crystal cavity to an external RF source has not been observed experimentally to the best of our knowledge.    

In this work, we use these two methods (self- and external injection locking) to improve the stability of a silicon optomechanical crystal cavity in the phonon lasing regime for a mechanical mode at $\Omega/2\pi \approx$ 3.5 GHz\cite{MER20_NP}. First, we modify the driving scheme of the cavity by adding a feedback loop that allows us to modulate the driving signal by the photodetected tone. We observe that, under such a closed-loop scheme, the long-term stability of the cavity acting as a PMO is improved \cite{HOR23-ACSPhot, CHE24_ACSP}. We further demonstrate that incorporating a fiber-delay loop into the system improves the phase-noise performance. Second, we use an external electrical tone to modulate the driving signal so that the self-sustained oscillations of the cavity are synchronized to it. Besides analyzing the first harmonic, we also show how the second and third harmonics of the generated optomechanical frequency comb are improved by the external locking. These results represent a further step toward low-power, small-footprint PMOs on silicon chips, with potential applications ranging from local oscillators for wireless communications to ultrasensitive mass sensing. 

\section {Optomechanical cavity and experimental setup}

\begin{figure}[htbp]
\centering\includegraphics[width =0.9 \textwidth]{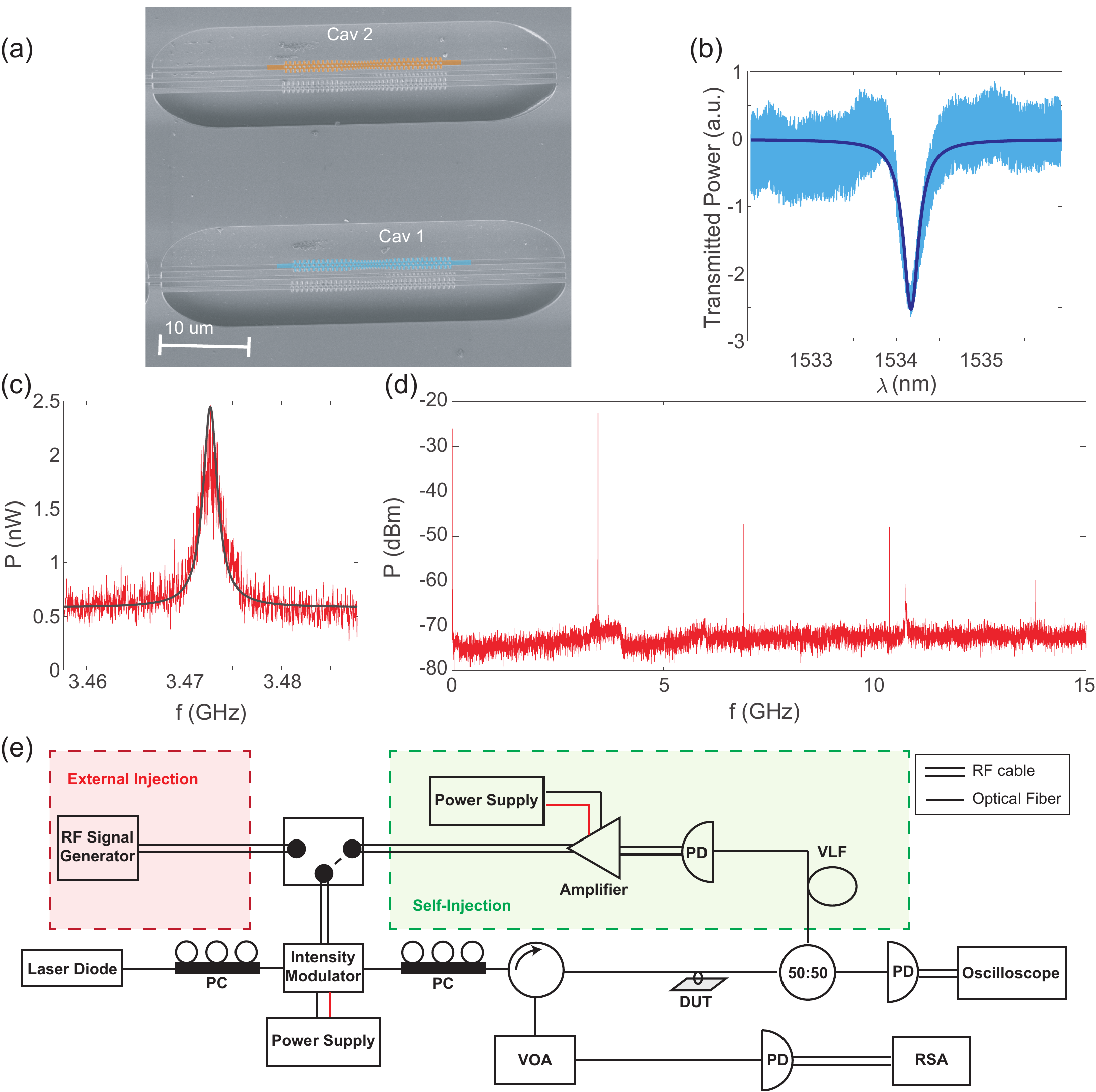}
\caption{\label{fig:setup} Description of the optomechanical cavities and the experiments for testing their stability in the phonon lasing regime. (a) SEM image of the optomechanical cavities under test; (b) Optical and mechanical (c) responses of cavity 1; (d) Detected RF response in the phonon lasing regime, showing the generated harmonics in a 15 GHz span. (e) Experimental setup used for both the self-injection and external injection locking experiments.}
\end{figure}

We have performed the experiments using the silicon optomechanical crystal cavities previously employed to demonstrate free-running phonon lasing \cite{MER20_NP,MER21_PRL,Ortiz2026}. A scanning electron microscope (SEM) image of the two nanostructures that have been characterized is shown in Fig. \ref{fig:setup} (a). Details about the fabrication are given in the Supporting Information, Section 1. Each nanostructure consists of two different suspended-nanobeam cavities with slight variations in their nominal parameters, coupled to an inner integrated waveguide ended in a photonic crystal mirror (not used in these experiments). Interestingly, the suspended nanobeams include both circular holes and corrugations on the sidewalls, which allow us to get highly-confined GHz mechanical modes within a full phononic bandgap \cite{Gomis2014}.

In our experiments, we only measured the cavities that are coloured. We can select each cavity by accurately placing the tapered-fiber loop in that region and assuming the optical resonance in the two cavities differs due to fabrication-induced variability, so only one of them is excited at the driving wavelength. For the case of cavity 1 (blue color), we measured an optical resonance at $\lambda \approx$ 1,535 nm with a Q factor $Q_O$ $\approx$ 7,000 (see Fig. \ref{fig:setup} (b)), and a mechanical mode at $\Omega_{\mathrm{M}}/2\pi$ $\approx$ 3.5 GHz with $Q_M$ $\approx$ 1,900 (Fig. \ref{fig:setup} (c)), with a vacuum optomechanical coupling rate $g_{OM}$ $\approx$ 540 kHz (obtained from COMSOL simulations). Similar values were obtained for cavity 2, which is nominally identical to cavity 1; the corresponding measurements are omitted here for brevity.

Phonon lasing in an optomechanical crystal cavity is achieved by blue-detuning the pump laser from the optical resonance so that radiation pressure provides mechanical gain through dynamical backaction \cite{AKM14_RMP}. When this optically induced gain exceeds the intrinsic mechanical losses, the mechanical mode undergoes self-sustained coherent oscillations. In our case, we can drive the cavity into the phonon lasing regime, as shown in Fig. \ref{fig:setup} (d). Noticeably, the strong pumping also enables the generation of an optomechanical comb \cite{MER20_NP}, of which we can see the first four harmonics. In this work, we will only consider the first three harmonics because the fourth one is outside the nominal detector bandwidth.

The experimental setup used for the self-injection- and external-injection-locking experiments is shown in Fig.~\ref{fig:setup}(e). A tunable fiber-coupled external-cavity diode laser (Santec TSL-570) generates the continuous-wave (CW) optical signal used to drive the cavity. The optical signal first passes through a polarization controller (PC) to optimize its polarization at the input of an intensity modulator (Photline MX-LN-PD-P-P-FA-FA). The modulator is operated at its quadrature-bias (QB) point by applying the appropriate DC bias voltage. A second PC controls the polarization of the light incident on the device under test (DUT), namely, the optomechanical cavity, which is coupled using a tapered-fiber loop~\cite{MER20_NP}. An optical circulator placed between the second PC and the DUT enables simultaneous measurements in transmission and reflection. In the transmission path, a 50/50 optical splitter divides the transmitted signal into two branches. In the first branch, the optical signal is detected using an amplified InGaAs photodetector (Thorlabs PDA20CS-EC) connected to an oscilloscope (Keysight DSO81204B Infiniium), allowing the optical transmission to be monitored. In the second branch, a 35-GHz photoreceiver (New Focus Model 1474-A) detects the RF modulation carried by the optical signal. In selected experiments, a variable-length fiber (VLF) reel is inserted before this photoreceiver. The VLF acts as a low-loss optical delay line, introducing a controlled delay in the detected optomechanical oscillation. For the self-injection-locking configuration, the photodetected RF signal is amplified using an RF amplifier (MITEQ MPN4-02001800-23P) and fed back to the intensity modulator. Alternatively, for the external-injection-locking configuration, the modulator is driven by an RF tone generated using a signal generator (Rohde \& Schwarz SMA100B). In the reflection path, the optical signal is attenuated using a variable optical attenuator (VOA) and detected with a photoreceiver (New Focus Model 1544-B, DC--12~GHz). The resulting RF signal is analyzed using a real-time spectrum analyzer (RSA; Anritsu MS2850A), which is employed to retrieve the mechanical spectrum, record time-resolved spectrograms of the mechanical mode, and measure the phase noise of the detected microwave tone.

\section{Self-injection locking experiments}

\begin{figure}[htbp]
\centering\includegraphics[width = 16cm]{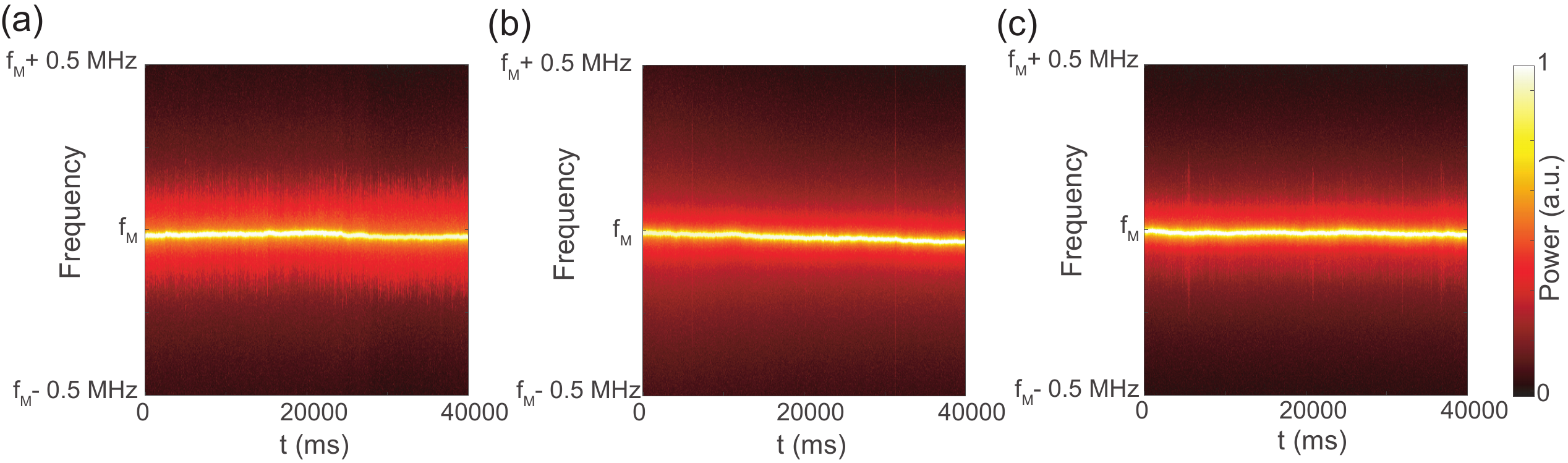}
\caption{\label{fig:spec} Self-injection locking experiments without VLF (cavity 1): Spectrogram of the detected microwave tone in the phonon lasing regime in three configurations: (a) without feedback ($f_M = 3.45525$ GHz), (b) with low amplification feedback ($f_M = 3.44795$ GHz), and (c) with high amplification feedback ($f_M = 3.44857$ GHz). Here, $f_{\mathrm{M}}$ denotes the central frequency of the spectrogram for each experimental realization.}
\end{figure}

For this set of experiments, we selected the self-injection path in the set-up depicted in Fig. \ref{fig:setup} (e)  but without the VLF. We measured cavity 1 when driven into the phonon lasing regime under two different conditions. First, we performed the measurements without connecting the feedback to the intensity modulator (free-running optomechanical PMO). Then, we connected the feedback and measured the response by varying the voltage applied to the intensity modulator, which changes the intensity of the applied feedback (self-injection locking optomechanical PMO). The spectrograms of these measurements are shown in Fig. \ref{fig:spec}, where we plot the detected tone for the free-running cavity as well as the cavity with feedback at the lowest and highest amplification, from (a) to (c), respectively. We can appreciate that the stability of the oscillator in the long-term regime improves when the feedback is applied. Specifically, the frequency excursion decreases from approximately $0.07~\mathrm{MHz}$ in the free-running regime to $0.03~\mathrm{MHz}$ and $0.02~\mathrm{MHz}$ at low and high feedback strengths, respectively. The shift in the central microwave frequency observed for different feedback conditions can be attributed to the optomechanical spring effect~\cite{CHE24_ACSP}.

\begin{figure}[htbp]
\centering\includegraphics[width =\columnwidth]{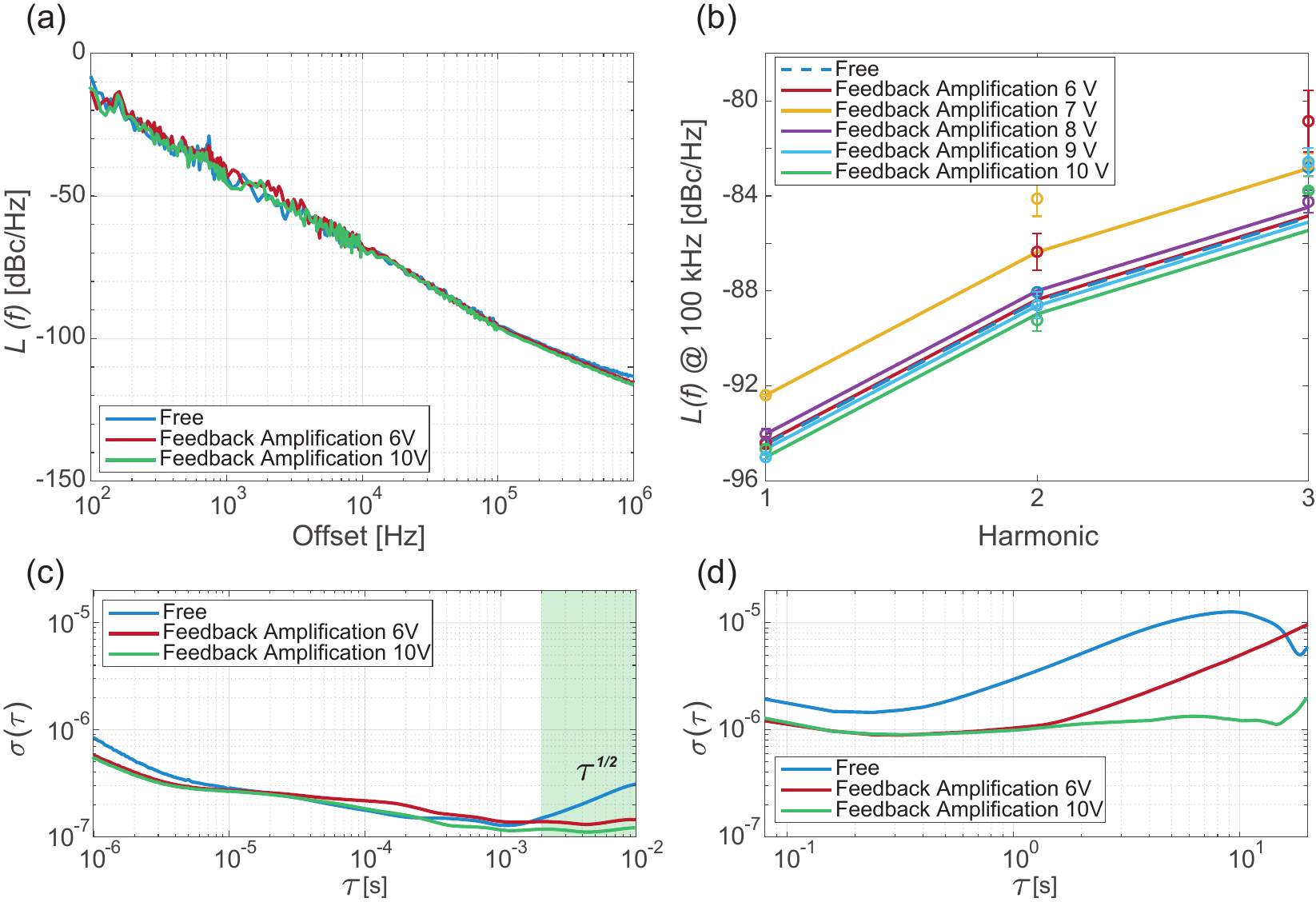}
\caption{\label{fig:fb-comp} Stability measurements of cavity 1 with feedback and without VLF. (a) Comparison of the phase noise of the cavity without self-injection locking, with self-injection locking with low amplification, and with self-injection locking with high amplification, and (b) the phase noise at 100 kHz for the first three harmonics of the cavity for different feedback amplifications; (c) Comparison of the Allan deviation extracted from the phase noise. The shaded region indicates the $\tau^{1/2}$ dependence of random-walk frequency noise in the free-running case. (d) Allan deviation extracted from the spectrogram of the three cases mentioned before.}
\end{figure}

We subsequently measured the phase noise of cavity 1 under self-injection locking without the VLF. For comparison, the corresponding results for the free-running cavity are provided in Section~2 of the Supporting Information. At the highest feedback strength, the measured phase noise is $-95~\mathrm{dBc/Hz}$ at a $100~\mathrm{kHz}$ offset, as shown in Fig.~\ref{fig:fb-comp} (a). Although the phase noise at this offset does not change substantially upon closing the feedback loop (Fig.~\ref{fig:fb-comp} (b) and Table~\ref{tbl:pn-fb}), other stability metrics exhibit a clear improvement. Observing the retrieved Allan deviation, shown in Fig.~\ref{fig:fb-comp} (c), \textcolor{black}{we can see that the contribution from the random-walk frequency noise is no longer present. The shaded region in Fig.~\ref{fig:fb-comp} (c) marks the range of $\tau$ where the free-running Allan deviation follows the $\sigma(\tau)\propto\tau^{1/2}$ dependence characteristic of this noise process. The decomposition of the phase noise and of the Allan deviation into the individual noise contributions, with their fitted slopes, is shown in Fig.~S2 of the Supporting Information.} The Allan deviation extracted from the spectrogram is also shown in Fig. \ref{fig:fb-comp} (d), and we can see that the retrieved values are significantly lower when the feedback loop is introduced. \textcolor{black}{The increase of the Allan deviation at long integration times for the lowest feedback strength originates from a slow linear frequency drift during that acquisition, and falls mostly in the range $\tau > 8$~s, where fewer than five independent averages are available within the 40-s record (see Supporting Information).} Noticeably, the phase noise measured at 100 kHz does not dramatically change in the two cases, as we can see in both Fig. \ref{fig:fb-comp} (b) and Table \ref{tbl:pn-fb}, but other parameters show improvements in the cavity with feedback. First, from the fitted {white frequency-noise} contribution, we see an improvement in the Lorentzian linewidth from 15 Hz to 12 Hz. We also retrieved the root mean square jitter ($J_{RMS}$), which measures the fluctuation in the time domain (see Supporting Information, Section 2). As shown in Table \ref{tbl:j-fb}, we can see that in the range between 100 Hz and 1 kHz there is an improvement in $J_{RMS}$ as we increase the intensity of the self-injection signal. Another remarkable difference is the disappearance of random-walk frequency variations, indicating that the system with feedback is more robust to thermal changes, even without the use of the VLF. The most significant change is present at longer integration times, meaning that the feedback loop has a larger impact on the stability of the resonance at longer times, reducing the frequency drift.

\begin{table}[]
  \caption{Phase Noise (dBc/Hz) at 100 kHz for the first three harmonics under different self-injection locking intensity}
  \label{tbl:pn-fb}
  \centering
\begin{tabular}{cccc}
\hline
Amplification & \begin{tabular}[c]{@{}c@{}}${L}(f)$ @ 100 kHz\\ $1^{st}$ Harmonic\end{tabular} & \begin{tabular}[c]{@{}c@{}}${L}(f)$ @ 100 kHz\\ $2^{nd}$ Harmonic\end{tabular} & \begin{tabular}[c]{@{}c@{}}${L}(f)$ @ 100 kHz\\ $3^{rd}$ Harmonic\end{tabular} \\ \hline
0 V           & -94.4                                                                              & -88.1                                                                              & -82.8                                                                              \\
6V            & -94.4                                                                              & -86.4                                                                              & -80.9                                                                              \\
7V            & -92.4                                                                              & -84.1                                                                              & -82.7                                                                              \\
8V            & -94.0                                                                              & -88.6                                                                              & -84.2                                                                              \\
9V            & -94.6                                                                              & -89.2                                                                              & -83.8                                                                              \\
10V           & -95.0                                                                              & -88.6                                                                              & -82.6                                                                              \\ \hline
\end{tabular}
\end{table}

\begin{table}[]  
\caption{RMS Jitter $J_{RMS}$ in the 100 Hz - 1kHz range for the first three harmonics with different self-injection locking intensity}
\label{tbl:j-fb}
\centering
\begin{tabular}{cccc}
\hline
Amplification & \begin{tabular}[c]{@{}c@{}}$J_{RMS}$ (ps)\\ $1^{st}$ Harmonic\end{tabular} & \begin{tabular}[c]{@{}c@{}}$J_{RMS}$ (ps)\\ $2^{nd}$ Harmonic\end{tabular} & \begin{tabular}[c]{@{}c@{}}$J_{RMS}$ (ps)\\ $3^{rd}$ Harmonic\end{tabular} \\ \hline
0 V           & 124.9                                                            & 115.5                                                            & 130.5                                                             \\
6V            & 122.9                                                            & 141.4                                                            & 114.2                                                             \\
7V            & 106.0                                                            & 117.5                                                            & 121.5                                                             \\
8V            & 133.7                                                            & 122.1                                                            & 117.2                                                             \\
9V            & 112.1                                                            & 105.8                                                            & 98.2                                                              \\
10V           & 111.3                                                            & 111.5                                                            & 113.5                                                             \\ \hline
\end{tabular}
\end{table}

\begin{figure}[htbp]
\centering\includegraphics[width = 16cm]{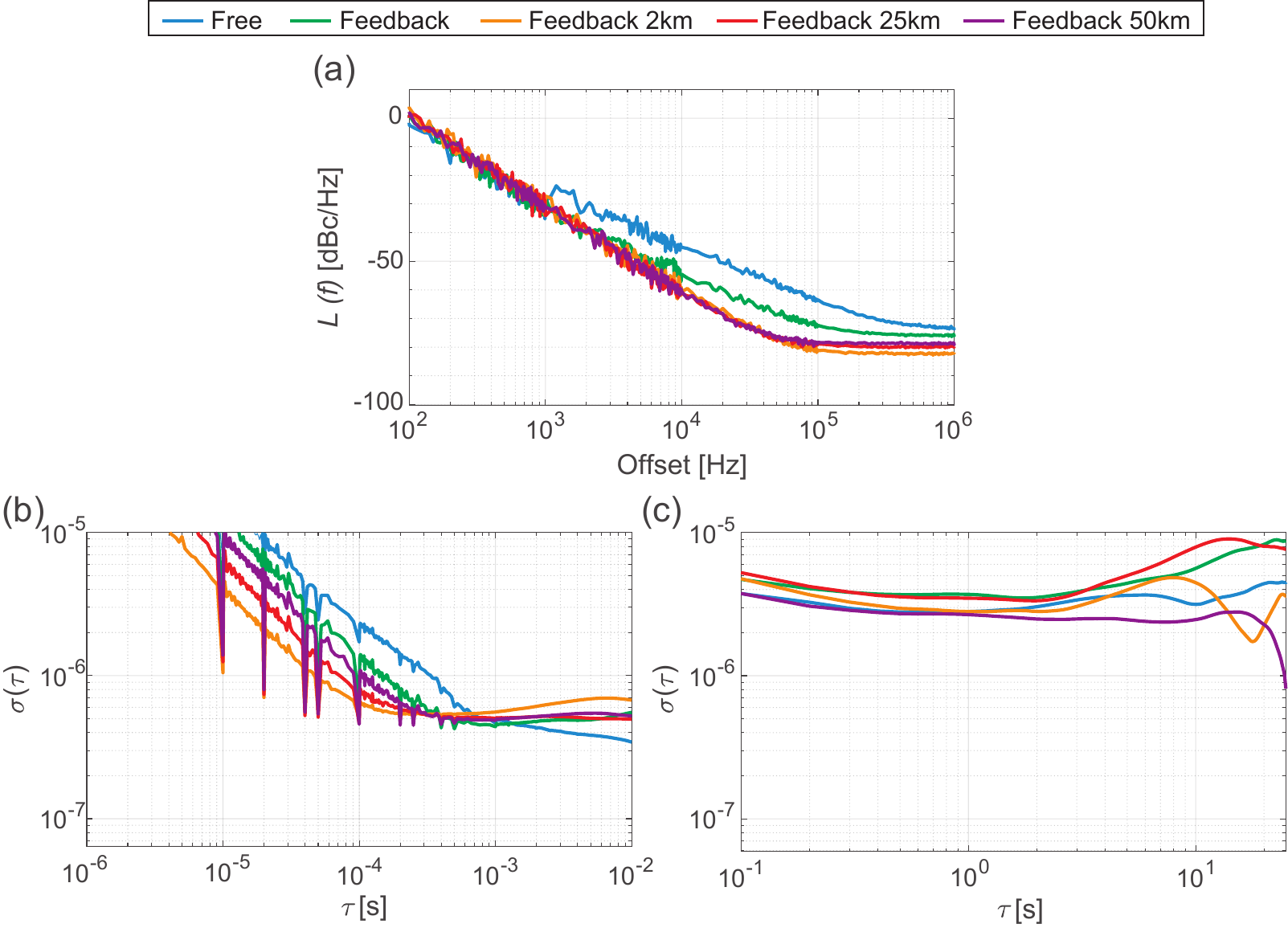}
\caption{\label{fig:carrete} Stability measurements of cavity 2 with feedback and VLF (different lengths). (a) Phase noise and (b) Allan deviation extracted from (a) the phase noise and (c) the spectrogram for the free-running cavity and with self-injection locking, varying the length of the VLF between the cavity and the photodetector.}
\end{figure}

To further reduce the phase noise, we introduced a variable-length fiber (VLF) between the cavity and the photodetector in the transmission path as shown in Fig.~\ref{fig:setup} (e). The VLF delays the transmitted optical signal and, consequently, the photodetected microwave tone that is fed back to the intensity modulator. This delayed feedback provides a phase-correlated reference that counteracts fluctuations of the free-running oscillation, thereby improving the phase-noise performance. Because optical fiber provides a long delay with relatively low propagation loss, the feedback delay can be substantially increased by using fiber lengths of up to several kilometers.~\cite{CHE24_ACSP, Zhang2022, Liu2018, Yao96-JOSAB}. 


\textcolor{black}{We investigated the dependence of the delayed-feedback stabilization on the loop length using cavity 2. Phase noise was measured under free-running operation, self-injection locking without the variable-length fiber (VLF), and self-injection locking with VLF lengths of 2, 25, and 50 km. As shown in Fig.~\ref{fig:carrete} (a), introducing the 2-km fiber delay substantially improves the phase noise. At an offset frequency of 100 kHz, the phase noise decreases from -63.5 dBc/Hz for the free-running oscillator to -72.4 dBc/Hz under self-injection locking without the VLF, and to -81.3 dBc/Hz with the 2-km VLF. This represents an overall reduction of approximately 18 dB relative to free-running operation, consistent with previous delayed-feedback experiments~\cite{HOR23-ACSPhot,CHE24_ACSP}. Further increasing the fiber length to 25 and 50 km does not provide additional improvement and instead produces a slight phase-noise degradation, revealing an optimum delay under the present experimental conditions. This behavior is consistent with the saturation reported in long-fiber optoelectronic oscillators. Although a longer fiber increases the delay and therefore the frequency-discrimination capability of the feedback loop, this benefit is eventually limited by fiber attenuation, chromatic dispersion, the increasing density of external-loop modes, and environmental fluctuations of the fiber delay. In particular, chromatic dispersion introduces a differential delay between the optical carrier and the optomechanically generated sidebands, modifying the amplitude and phase of the detected feedback signal. The corresponding Allan-deviation measurements in Fig.~\ref{fig:carrete} (b) show a similar dependence on fiber length. Although cavity 2 exhibits higher free-running phase noise than cavity 1, the measured reduction demonstrates the effectiveness of the delayed-feedback scheme and identifies 2 km as the optimum fiber length among the configurations investigated.}

\section{External injection locking experiments}

\begin{figure}[htbp]
\centering\includegraphics[width = 14cm]{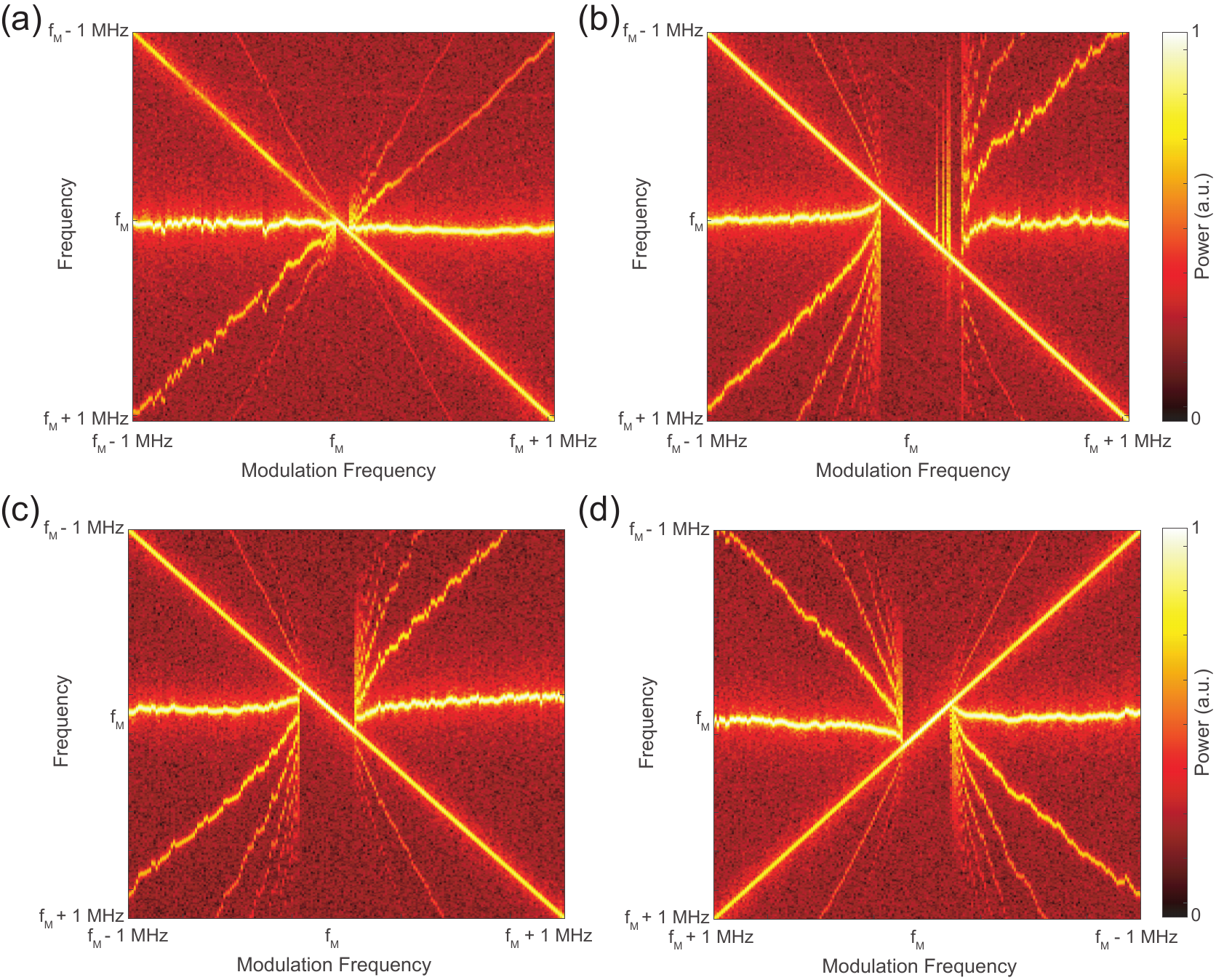}
\caption{\label{fig:synch-p} Locking to an external RF source in the phonon lasing regime for cavity 1: Power Spectral Density (PSD) as a function of the RF modulation tone frequency with an intensity of (a) 10 dBm and (b) 12 dBm. In these experiments, $f_M = 3.4540$ GHz. Locking to an external RF source in the phonon lasing regime: Measured PSD as a function of the modulation signal for an RF tone with an intensity of 12 dBm,  shifting the tone (c) from lower to higher frequencies, and (d) from higher to lower frequencies. In these experiments, $f_M = 3.4538$ GHz.}
\end{figure}

We also performed measurements to study the effect of an external RF tone on the response of the cavity - in this case, cavity 1 - in the phonon lasing regime. This test used a variation of the original setup shown in Fig. \ref{fig:setup} (e), with an RF signal generator connected to the intensity modulator instead of the photodetected signal (external injection red-shadowed region) without the VLF. We swept the frequency of the applied RF tone signal across the mechanical oscillation frequency and measured the detected spectrum. The results, depicted in Fig. \ref{fig:synch-p}, show that there is a frequency region in which the phonon lasing synchronizes with the external tone.  The width of the synchronization region can be controlled by the intensity of the RF tone: if we increase the power of the RF input from 10 dBm (Fig. \ref{fig:synch-p} (a)) to 12 dBm (Fig. \ref{fig:synch-p} (b)), we observe that the synchronization region gets broader (from 60 kHz to 380 kHz), a behavior expected from an Arnold tongue \cite{ROD21_NCom,ARR21_NP}. \textcolor{black}{Close to the boundaries of the synchronization region, additional spectral components and localized maxima in the measured PSD can be observed. Outside the locked region, the optomechanical oscillator and the external modulation tone remain at slightly different frequencies, producing beating and nonlinear mixing components separated by the residual frequency difference $f_{\mathrm{b}}$ between the optomechanical oscillator and the RF tone. As the system approaches the locking boundary, $f_{\mathrm{b}}$ decreases and the corresponding spectral components converge towards the principal oscillation peak, giving rise to the fan-like structures observed near the synchronization boundaries. Complex transient dynamics, such as phase slips or intermittent locking, may also contribute to the spectral response in this region. Nevertheless, the present PSD maps do not allow us to identify unambiguously a quasiperiodic regime or a specific bifurcation mechanism. Such an identification would require dedicated time-domain measurements and a systematic nonlinear-dynamics analysis with finer resolution in the RF frequency and modulation power.}

We then studied whether the sweep direction affects the center of this synchronization region. To do this, we made a sweep from lower to higher frequencies, as seen in Fig. \ref{fig:synch-p} (c), and immediately after, we performed the same scan, but shifting from higher to lower frequencies, as shown in Fig. \ref{fig:synch-p} (d). When comparing these two measurements, we see that they have similar locking spans: 250 kHz and 220 kHz, respectively, but the region center shifts by 0.1 MHz: from $3.4537$ GHz when increasing the frequency to $3.4538$ GHz when decreasing it. \textcolor{black}{This dependence on the sweep direction is consistent with hysteresis or multistability in the nonlinear oscillator close to the synchronization transition. However, determining the precise dynamical mechanism responsible for this behavior would require a dedicated analysis beyond the scope of the present study}.

\begin{table}[]
\caption{Phase noise (dBc/Hz) at 100 kHz for the first three harmonics of cavity 1 with different external injection locking intensity}
\label{tbl:pn-sync}
\centering
\begin{tabular}{cccc}
\hline
Amplification & \begin{tabular}[c]{@{}c@{}}${L}(f)$ @ 100 kHz\\ $1^{st}$ Harmonic\end{tabular} & \begin{tabular}[c]{@{}c@{}}${L}(f)$ @ 100 kHz\\ $2^{nd}$ Harmonic\end{tabular} & \begin{tabular}[c]{@{}c@{}}${L}(f)$ @ 100 kHz\\ $3^{rd}$ Harmonic\end{tabular} \\ \hline
Free-Running  & -92.0                                                                              & -79.6                                                                              & -81.0                                                                              \\
-15 dB        & -93.9                                                                              & -86.1                                                                              & -83.4                                                                              \\
-10 dB        & -94.4                                                                              & -87.1                                                                              & -83.3                                                                              \\
-5 dB         & -93.9                                                                              & -86.5                                                                              & -83.5                                                                              \\
0 dB          & -93.8                                                                              & -85.6                                                                              & -83.6                                                                              \\
4 dB          & -94.6                                                                              & -85.2                                                                              & -84.2                                                                              \\
6 dB          & -96.3                                                                              & -84.1                                                                              & -85.8                                                                              \\
8 dB          & -93.13                                                                             & -83.9                                                                              & -80.9                                                                              \\
10 dB         & -97.8                                                                              & -84.4                                                                              & -86.7                                                                              \\ \hline
\end{tabular}
\end{table}

\begin{table}[]
\caption{RMS Jitter on the 100 Hz - 1kHz range for the first three harmonics of cavity 1 with different external injection locking intensity}
\label{tbl:j-sync}
\centering
\begin{tabular}{cccc}
\hline
Amplification & \begin{tabular}[c]{@{}c@{}}$J_{RMS}$ (ps)\\ $1^{st}$ Harmonic\end{tabular} & \begin{tabular}[c]{@{}c@{}}$J_{RMS}$ (ps)\\ $2^{nd}$ Harmonic\end{tabular} & \begin{tabular}[c]{@{}c@{}}$J_{RMS}$ (ps)\\ $3^{rd}$ Harmonic\end{tabular} \\ \hline
Free-Running  & 112.4                                                                              & 122.4                                                                              & 131.7                                                                              \\
-15 dB        & 139.6                                                                              & 133.7                                                                              & 221.5                                                                              \\
-10 dB        & 187.3                                                                              & 164.0                                                                              & 154.6                                                                              \\
-5 dB         & 2.5                                                                                & 2.41                                                                               & 2.32                                                                               \\
0 dB          & 1.04                                                                               & 1.05                                                                               & 1.19                                                                               \\
4 dB          & 0.48                                                                               & 0.55                                                                               & 0.41                                                                               \\
6 dB          & 0.26                                                                               & 0.68                                                                               & 0.26                                                                               \\
8 dB          & 0.34                                                                               & 0.63                                                                               & 0.38                                                                               \\
10 dB         & 0.25                                                                               & 0.65                                                                               & 0.19                                                                               \\ \hline
\end{tabular}
\end{table}

\begin{figure}[htbp]
\centering\includegraphics[width = \columnwidth]{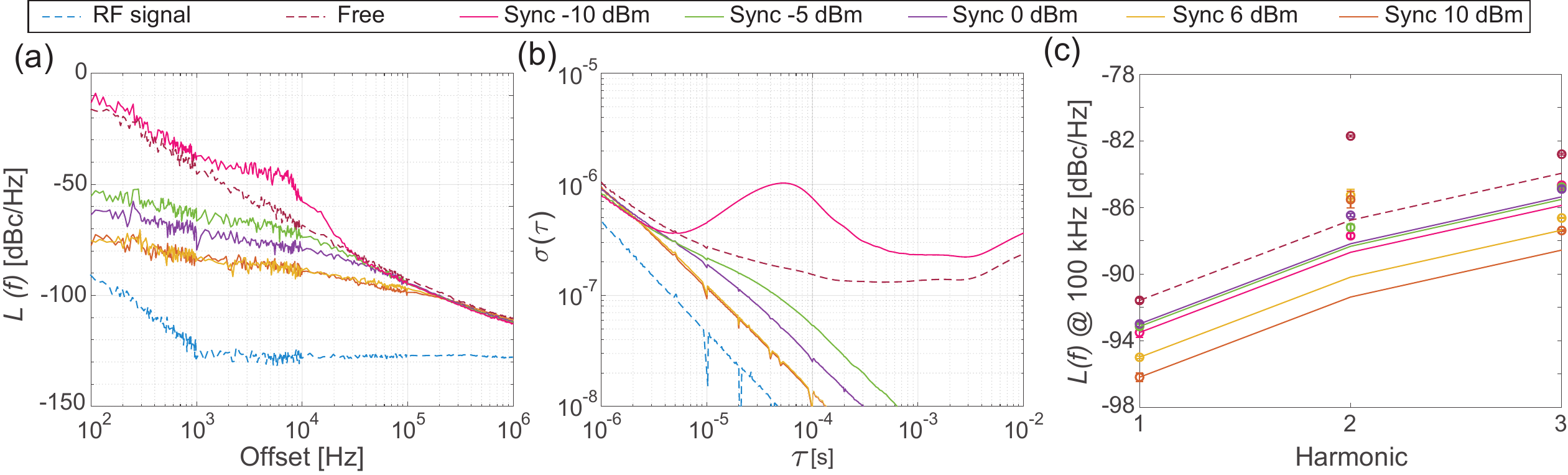}
\caption{\label{fig:synch-pn} Measured phase noise in cavity 1 under external locking. (a) Phase Noise of the externally injection-locked signal, and of the free resonator and isolated tone for reference, and (b) the Allan deviation extracted from it. (c) Phase noise at 100 kHz for the first three harmonics for the free and externally injection-locked signal.}
\end{figure}

We also analyzed the phase noise of the synchronized signal for different input powers and compared it to the phase noise of the RF signal input when the oscillator is free-running. The results are shown in Fig. \ref{fig:synch-pn} (a), and a comparison of the phase noise at 100 kHz for the first three harmonics is also shown in Fig. \ref{fig:synch-pn} (c), with the data in Table \ref{tbl:pn-sync}. From these data, we can see that for all three harmonics the phase noise is dramatically reduced, signifying that the stability of the oscillator is improved. \textcolor{black}{Notice that the phase noise of the higher-order harmonics does not follow a strictly monotonic $20\log_{10}(N)$ dependence. This relation applies to ideal frequency multiplication, whereas the phase noise was measured independently at each photodetected harmonic and therefore also depends on the carrier power, signal-to-noise ratio, nonlinear transduction, and measurement noise floor. These harmonic-dependent contributions may account for the slightly lower phase noise measured for the third harmonic relative to the second. This small difference should not be interpreted as intrinsically better phase stability of the third harmonic, since both higher-order harmonics exhibit substantially higher phase noise than the fundamental.} 

We can also see this effect on the measured jitter, with its values given in Table \ref{tbl:j-sync}: there is a noticeable improvement, reducing it from 112.4 ps in the free-running configuration to 0.25 ps with high RF amplification, which is a three-order-of-magnitude improvement. We can also see the retrieved Allan deviation in Fig. \ref{fig:synch-pn} (b), from which we can infer that for the synchronized signal, the phase noise is similar to that of the RF tone at a lower offset frequency, indicating suppression of random-walk and flicker-frequency noise. When the RF tone power is reduced, the signal resembles the free-oscillation phase noise. At high offset, the phase noise is correlated with the white phase noise and is similar to that from the free cavity, never achieving values comparable to the RF tone. It is also noticeable that when the RF signal is low, there is no synchronization, and we get a signal with more phase noise than the original. This is due to the different harmonics that form near the two similar frequencies as a result of the beating of the injected signal with the higher-order harmonics, which results in lateral sidebands as shown in Fig. \ref{fig:synch-p}.

\section{Conclusion}

In this work, we have analyzed experimentally how injection locking improves the stability of a silicon optomechanical crystal cavity performing as a PMO in the phonon lasing regime at about 3.5 GHz. In the case of self-injection locking without using a fiber loop, the phase noise at $100$ kHz remained mostly unaffected. However, we observe the suppression of thermal noise sources and, more remarkably, a reduction in frequency drift.  When a fiber loop was introduced in the feedback path, we observed a drastic improvement ($\approx$ 20 dB) in the phase noise for a fiber length of 2 km. This means that self-injection locking can greatly improve the long-term stability of the resonator, which can be useful in many sensing applications by reducing measurement uncertainty and enormously improving the accuracy of the results. For external locking, we can achieve synchronization of the signal to an external, highly stable RF tone. Here, a noticeable improvement was achieved, reducing the root mean square jitter from 112.4 ps in the free-running configuration to 0.25 ps with high RF amplification, which is a three-order-of-magnitude improvement. Besides synchronization, external locking reduces the phase noise of the system at 100 kHz by up to $\approx$ 6 dB. 

\textcolor{black}{These results confirm that the stability of the free-running optomechanical cavity presented in Ref. \cite{MER20_NP} can be improved using injection-locking, confirming the results in Refs. \cite{HOR23-ACSPhot,CHE24_ACSP}. In addition, we show that such optomechanical oscillators can also be synchronized to an external source at GHz frequencies.} Importantly, optomechanical PMOs may provide a particularly competitive route to microwave generation below 15 GHz, where achieving comparably low repetition rates with Kerr microcombs generally requires larger resonators and substantial optical pump power. Their intrinsically small footprint and low-power operation could therefore make optomechanical oscillators an advantageous solution for power- and size-constrained microwave-photonic systems. These results represent a step forward in the development of low-power, on-chip PMOs for applications such as local-oscillator generation, timing, radar and satellite communications, frequency synthesis, microwave-photonic processing, and high-resolution sensing.

\section*{Funding sources}

This work was financially supported by the Agencia Estatal de Innovación (MCIN/AEI/ 10.13039/ 501100011033) under grant No. PID2024-157370NB-I00 (INCEPTION) and by the European Commission under Grant HORIZON-CL4-2022-RESILIENCE-01-10 101091968 (MAGNIFIC).

\section*{Supporting information}

The following files are available free of charge.
\begin{itemize}
  \item Supporting Information: Details on the fabrication of the sample used in this work and calculations of stability parameters.
\end{itemize}

\bibliography{feedback.bib}

\end{document}